\documentclass[fleqn,usenatbib]{mnras}

\usepackage{newtxtext,newtxmath}

\usepackage[T1]{fontenc}

\DeclareRobustCommand{\VAN}[3]{#2}
\let\VANthebibliography\thebibliography
\def\thebibliography{\DeclareRobustCommand{\VAN}[3]{##3}\VANthebibliography}

\usepackage{graphicx}	
\usepackage{amsmath}	
\usepackage{xcolor}

\title[Inner and outer planets with TESS and Gaia]{Close-in planets are more common around stars with Gaia DR4 giant planets}

\author[K. Cui et al.]{
Kaiming Cui,$^{1,2}$\thanks{E-mail: Kaiming.Cui@warwick.ac.uk}
David J. Armstrong,$^{1,2}$
Andreas Hadjigeorghiou,$^{1,2}$
Marina Lafarga$^{1,2}$
\newauthor
\\
$^{1}$Department of Physics, University of Warwick, Gibbet Hill Road, Coventry CV4 7AL, UK\\
$^{2}$Centre for Exoplanets and Habitability, University of Warwick, Gibbet Hill Road, Coventry CV4 7AL, UK\\
}

\date{Accepted XXX. Received YYY; in original form ZZZ}

\pubyear{\the\year{}}

\begin{document}
\label{firstpage}
\pagerange{\pageref{firstpage}--\pageref{lastpage}}
\maketitle

\begin{abstract}
Whether close-in planets are more common in systems with outer giant planets provides a test of how planetary systems form. We combine a uniform sample of close-in planet candidates (0.5--16\,d, 2--20\,$\mathrm{R}_\oplus$) detected in \textit{TESS} with outer giant planets from the \textit{Gaia} DR4 exoplanet candidate catalogue. These outer planets are selected using \textit{Gaia} data alone and consist mostly of super-Jupiters at 2--3\,au. We measure the enhancement factor, $f = P(\mathrm{inner}\mid\mathrm{outer})/P(\mathrm{inner})$, starting with \textit{Gaia}'s outer giants, and calibrate \textit{TESS}'s sensitivity using control samples matched to each \textit{Gaia} host. Based on 11 joint systems, weighted by the reliabilities of both planets, close-in planets are $f = 3.10^{+1.18}_{-0.94}$ times as common around stars with a \textit{Gaia} giant planet as around similar field stars, with $f>1$ at 99.7 per cent probability; for sub-Neptunes (2--4\,$\mathrm{R}_\oplus$), we find $f = 3.79^{+1.75}_{-1.33}$. Combined with published \textit{TESS} occurrence rates, this implies that $29^{+11}_{-9}$ per cent of stars with a \textit{Gaia} giant planet host a close-in planet of 2--20\,$\mathrm{R}_\oplus$. Our result is robust to different selection criteria, agrees with most previous findings. These results favour a picture in which the formation of inner and outer planets is mutually enhanced, rather than one in which outer giants suppress the formation of inner planets.
\end{abstract}




\section{Introduction}
Planets exhibit a wide diversity of properties, reflecting the different pathways of their formation and subsequent evolution. Many of these differences are thought to be linked to where planets formed in their natal protoplanetary discs and to how they moved afterwards. The architectures of planetary systems therefore preserve information about the connection between inner and outer planets. A giant planet beyond the snow line may cut off the inward flow of solids that builds close-in planets \citep[e.g.,][]{lambrechtsSeparatingGasgiantIcegiant2014,morbidelliGreatDichotomySolar2015,bitschGiantsAreBullies2023}, or stir up an inner system dynamically \citep[e.g.,][]{huangDynamicallyHotSuperEarths2017,mustillEffectsExternalPlanets2017,puEccentricitiesInclinationsMultiplanet2018}; alternatively, both kinds of planet may form more readily in discs rich in solids \citep[e.g.,][]{idaDeterministicModelPlanetary2004,fischerPlanetMetallicityCorrelation2005,petiguraCaliforniaKeplerSurveyIV2018a}. Whether close-in planets are more or less common in systems with an outer giant planet is thus a direct test of these processes \citep[e.g.][]{zhuSuperEarthCold2018}.

If we could find every planet in each system, the demographics of planetary architectures would be straightforward. In practice, each detection method is sensitive to only part of the parameter space. For example, transits find close-in planets efficiently, whereas outer planets require radial velocities (RVs), astrometry or direct imaging. Inner and outer planets have therefore mostly been studied separately, and relating them requires a coherent treatment of the detection efficiencies and biases of each method. Earlier measurements often applied RV follow-up to inner-planet systems. They found that cold Jupiters (CJs) occur 2--3 times more frequently in systems with close-in super-Earths (SEs; 1--4\,$\mathrm{R}_\oplus$ or 1--10\,$\mathrm{M}_\oplus$) than around field stars \citep{zhuSuperEarthCold2018,bryanExcessJupiterAnalogs2019,rosenthalCaliforniaLegacySurvey2022,gajendranConstrainingPlanetaryFormation2024,vanzandtTESSKeckSurvey2025}. Others found a weaker or no excess \citep{bonomoColdJupitersImproved2023,bonomoColdJupitersSmall2025}, or one that depends on metallicity and stellar mass \citep{bryanFriendsNotFoes2024,zhuMetallicityDimensionSuper2024,bryanResolvingSuperEarthGas2025,chenSubNeptunesShowStronger2026a}; but see \citet{vanzandtNoEvidenceMetallicitydependent2024}. \citet{lefevre-forjanSaturnsNotSuperJupiters2025} found the excess for Saturns but not for super-Jupiters. In the reverse direction, \citet{liuTESSPlanetsKnown2026} found that hot SEs transit stars with known CJs several times more often than expected from field-star occurrence rates, whereas \citet{ruggieriGAPSProgrammeHARPSN2026} found no excess of small close-in planets in CJ systems. \citet{knutsonFRIENDSHOTJUPITERS2014} showed that hot Jupiters (HJs) often have massive distant companions. However, all these results are based, to some extent, on heterogeneous samples of either outer giants or inner planets.

\textit{Gaia} DR4 \citep{brownGaiaDataRelease2026} provides an unprecedented opportunity. Its all-sky, 5.5-year coverage of high-precision astrometric observations systematically discovered thousands of outer planet candidates. At the same time, \textit{TESS} \citep{rickerTransitingExoplanetSurvey2014} has accumulated full-sky observations, and several large-scale demographic results are already available \citep[e.g.,][hereafter Paper~I and Paper~II]{cuiDemographicsCloseinTESS2026,cuiDemographicsCloseinTESS2026a}. Combining these two surveys can refine previous results in a less biased and more uniform way. Using \textit{Gaia} DR2 and DR3 astrometry, \citet{rochonFirstLookAstrometric2026} found a modest excess of outer companions of 1--80\,$\mathrm{M_J}$ around stars with super-Earths and sub-Neptunes. While we were writing this manuscript, \citet{lammersExcessGaiaGiant2026} found that \textit{Gaia} DR4 giants are $2.7^{+1.4}_{-1.0}$ times as common around K dwarfs with small \textit{TESS} Objects of Interest (TOIs) as around control stars, from their own search of the DR4 epoch astrometry. 

In this work, we combine the close-in planet candidates of Papers~I and II, uniformly detected by \textit{TESS} \citep{lafargaAutomaticSearchTransiting2026}, with the outer giant planets identified by \textit{Gaia} DR4 \citep{collaborationGaiaDataRelease2026} around the same 2.1 million stars. We measure the enhancement from the \textit{Gaia} side, so that \textit{Gaia}'s completeness drops out, and calibrate \textit{TESS}'s sensitivity with control stars matched to each \textit{Gaia} host. Section~\ref{sec:data} describes the data, Section~\ref{sec:methods} outlines the method, and Section~\ref{sec:results} presents the results. We test their robustness in Section~\ref{sec:robust} and compare them with previous results in Section~\ref{sec:comp}. Section~\ref{sec:conclusion} summarises our conclusions.

\section{Data prep}\label{sec:data}
\subsection{TESS stellar and planet sample}
Our parent sample $S$ consists of the FGK main-sequence stars of \citet[][hereafter Paper~I]{cuiDemographicsCloseinTESS2026} and \citet[][Paper~II]{cuiDemographicsCloseinTESS2026a}, observed in the full-frame images processed by the \textit{TESS} Science Processing Operations Center \citep[SPOC;][]{caldwellTESSScienceProcessing2020,doyleTESSSPOCFFITarget2024}. For its 2\,097\,359 entries in the \textit{TESS} Input Catalogue \citep[TIC;][]{stassunRevisedTESSInput2019}, we cross match their \textit{Gaia} DR2 \citep{brownGaiaDataRelease2018a} identifier in the TIC with their \textit{Gaia} DR3 identifier \citep{vallenariGaiaDataRelease2023} through the \texttt{gaiadr3.dr2\_neighbourhood} table. We link DR3 sources to DR4 through \texttt{gaiadr4.dr3\_neighbourhood}, keeping the closest probable match.

Our inner planets are the 1301 planet candidates of Papers~I and II with $0.5 < P_{\rm orb} < 16$\,d and $2 < R_\mathrm{p} < 20\,\mathrm{R}_\oplus$, around 1264 stars of $S$, 29 of which host more than one planet. They were found with our search pipeline \citep{lafargaAutomaticSearchTransiting2026} and vetted with \texttt{RAVEN} \citep{hadjigeorghiouRAVENRAnkingValidation2026}, which gives the probability that a candidate is a planet rather than each of several false-positive scenarios. As in Papers~I and II, we take the smallest of these probabilities as the reliability $r_k$ of candidate $k$; all of them are vetted candidates ($r_k > 0.9$).

\subsection{Gaia DR4 planet candidates}
Our outer planets come from the \textit{Gaia} DR4 catalogue of exoplanet candidates \citep{collaborationGaiaDataRelease2026}. The catalogue selected its astrometric candidates (Gaia-ASOIs) from the companion masses in the DR4 tables \texttt{nss\_masses} and \texttt{nss\_masses\_supp} with three rules, recorded in its column \texttt{origin}: 
\begin{enumerate}
\item \textit{ExoProba}: $P_\mathrm{exo} > 0.1$, where $P_\mathrm{exo}$ (\texttt{exoplanet\_candidate\_hrd\_proba}) is the probability that the companion mass $m_2$ is below $20\,\mathrm{M_J}$ (Section~\ref{sec:rG});
\item \textit{LowmassProba}: $P_\mathrm{low} > 0.5$, where $P_\mathrm{low}$ (\texttt{lowmass\_candidate\_hrd\_proba}) is the probability that $m_2 < 80\,\mathrm{M_J}$, with the 16th percentile of $m_2$ below $30\,\mathrm{M_J}$, which is near the lowest occurrence of the brown dwarf desert \citep{cuiUniversalBrownDwarf2026};
\item \textit{M2Upper}: the 84th percentile of $m_2$ below $30\,\mathrm{M_J}$.
\end{enumerate}
These rules use \textit{Gaia} data alone.
We select all Gaia-ASOIs whose origin contains at least one of the three rules, yielding 8009 candidates, consistent with \citet{collaborationGaiaDataRelease2026}.
The DR4 catalogue also includes candidates added by \textit{Gaia} DR3 and known planets with published orbits, etc. We deliberately exclude them because they may bias the Gaia sample's uniformity.

For each Gaia exoplanet candidate, we take the mass that the rules selected, from \texttt{nss\_masses\_supp} where a star appears in both tables, as the catalogue does, and the orbit it comes from, in \texttt{nss\_two\_body\_orbit} or \texttt{nss\_multiple\_orbits} and their supplementary versions. The orbits come from two pipelines. The `unresolved-binary pipeline' (Arenou, F. e. a. 2026, in prep.)  fits sources from distance- and magnitude-limited lists (solution types \texttt{Orbital} and \texttt{OrbitalPoorlyConstrained}). The `exoplanet pipeline' \citep{sahlmannGaiaDataRelease2026} also fits orbits with an acceleration, a jerk or a second orbit (\texttt{OrbitalAlternative} and its variants). Its input list covers the stars within about 200\,pc, but also includes known planet hosts and young stars farther out \citep{collaborationGaiaDataRelease2026}, so we use exoplanet pipeline solutions only for parallaxes above 5\,mas. For a two-orbit solution, we take the orbit that matches the corresponding mass.

We keep companions with $P_{\rm orb} > 100$\,d, consistent with outer giant planets. Finally, we remove the orbits that DR4's diagnostics flag as likely spurious \citep{collaborationGaiaDataRelease2026}: one partially resolved source, with \texttt{ipd\_frac\_multi\_peak} $> 10$, and three signals with $P_{\rm orb} < 1$\,yr that follow the scanning pattern, with \texttt{astro\_scanangle\_ampl35\_over\_error} $> 5$. Table~\ref{tab:gaia_selection} summarises the selection. Our \textit{Gaia} hosts $H$ are the 3201 stars of $S$. The orbits of 2869 of them come from the unresolved-binary pipeline (431 \texttt{OrbitalPoorlyConstrained}), of 331 from the exoplanet pipeline, and of one from a joint fit of the astrometry and \textit{Gaia} RVs.

\begin{table}
\centering
\caption{Selection of the \textit{Gaia} DR4 planet candidates.}
\label{tab:gaia_selection}
\begin{tabular}{lr}
\hline
Selection & Candidates \\
\hline
Chosen by the catalogue's rules & 8009 \\
$P > 100$\,d & 7830 \\
Exoplanet-pipeline solutions only within 200\,pc & 7813 \\
Around stars of $S$ & 3205 \\
Not flagged as spurious & 3201 \\
\hline
\end{tabular}
\end{table}

\subsection{Reliability of \textit{Gaia} planets}
\label{sec:rG}

Not every \textit{Gaia} candidate is a planet. We weight each host by the probability $r_G$ that its companion is a planet, $m_2 < m_\mathrm{max}$. Our fiducial $m_\mathrm{max} = 20\,\mathrm{M_J}$ is the boundary adopted by DR4 and by \citet{bryanExcessJupiterAnalogs2019}. The deuterium-burning limit, $13\,\mathrm{M_J}$, is a variant, and will be discussed in Section~\ref{sec:robust}.

For most hosts, we adopt $r_G = P_{\rm exo}$. In DR4, $P_{\rm exo}$ is derived from the position of the host in the Hertzsprung--Russell diagram. It quantifies the probability that the companion is dark rather than a nearly equal-mass luminous binary, while accounting for the uncertainty in the companion mass.
DR4 does not provide $P_{\rm exo}$ for 241 hosts. For 187 of these, DR4 does report \texttt{lowmass\_candidate\_hrd\_proba}, which follows same method as $P_{\rm exo}$, but for $m_2<80\,M_{\rm J}$, denoted as $P_{\rm low} \equiv P(m_2 < 80\,M_{\rm J})$. For these systems, we estimate the probability that the companion is dark as $P({\rm dark}) = {P_{\rm low}}/{P(m_2 < 80\,M_{\rm J} \mid {\rm dark})}$, where $P(m_2 < 80\,M_{\rm J} \mid {\rm dark})$ is computed from the posterior mass distribution. In some cases, $P(m_2 < 80\,M_{\rm J} \mid {\rm dark}) < P_{\rm low}$, then we set $P({\rm dark}) = 1$. For the remaining 54 hosts, DR4 provides neither probability, we assume $P({\rm dark}) = 1$. 
Therefore, for these 241 hosts, the reliability $r_G = P({\rm dark}) \times P(m_2 < 20\,M_{\rm J} \mid {\rm dark})$.

Summed over all hosts $H$, the total reliability corresponds to 1687 planet hosts for $m_{\max} = 20\,M_{\rm J}$.
When weighted by $r_G$, statistics show the companions have mass distribution (median and 68 per cent intervals) of $9.9^{+6.6}_{-4.5}\,\mathrm{M_J}$ and orbital period distribution (median and 68 per cent intervals) of $1425^{+358}_{-560}$\,d. Thus, the \textit{Gaia} planets are predominantly super-Jupiters at orbital separations of roughly 2--3 au.

\subsection{Systems with both an inner and an outer planet}
\label{sec:joint}
\begin{figure*}
    \centering
    \includegraphics[width=0.9\linewidth]{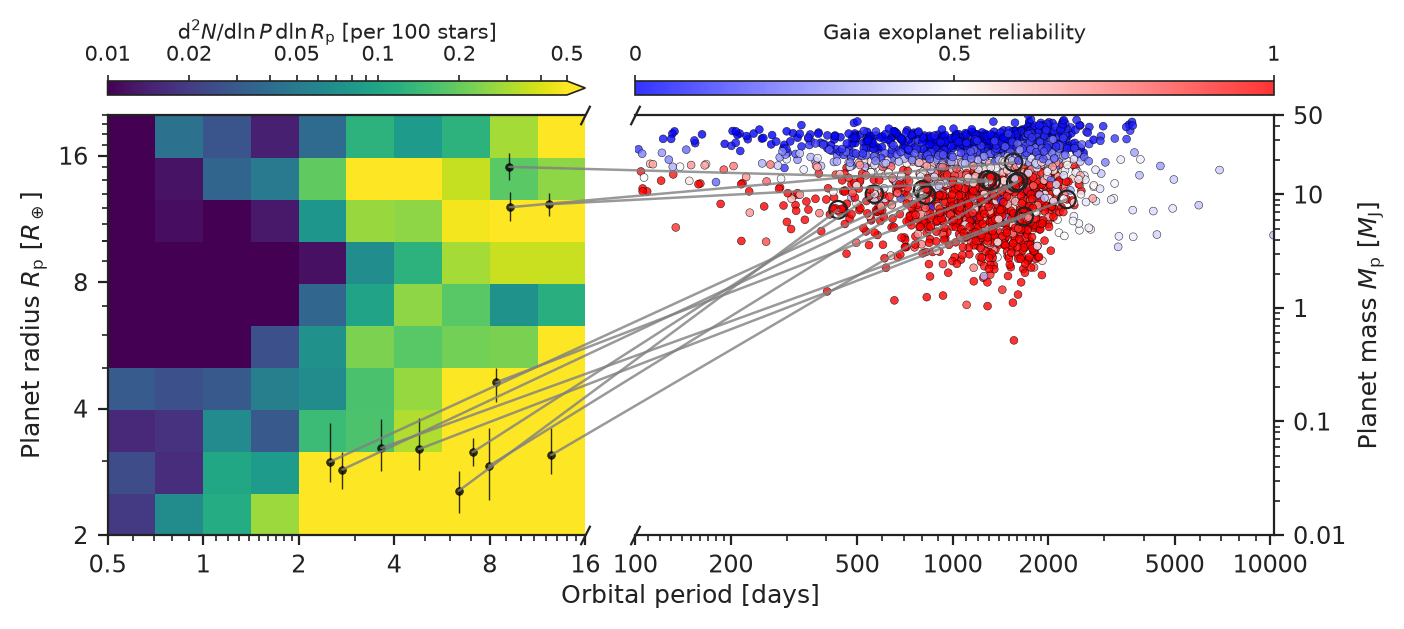}
    \caption{Parameter space explored in this work. Left part: occurrence rate density map ($\mathrm{d}^2N / (\mathrm{d}\ln P \, \mathrm{d}\ln R_{\mathrm{p}})$ per 100 stars) for the TESS-SPOC FGK main-sequence stars from Paper~I. Right part: the selected Gaia DR4 sample of outer giant planets around the same stars. The period axis is broken between the two panels, which have separate vertical axes. For illustration only, the mass axis is scaled so that 0.01 and $50\,M_{\mathrm{J}}$ align with 2 and $20\,R_{\oplus}$, respectively. The thin black lines link inner TESS planet candidates and their corresponding outer companions in the same systems.}
    \label{fig:inner-outer-sketch}
\end{figure*}

Cross matching with our \textit{TESS} candidates and Gaia exoplanet catalogue, we get eleven \textit{Gaia} systems containing 12 \textit{TESS} candidates (Fig.~\ref{fig:inner-outer-sketch}). Seven have sub-Neptunes of 2--4\,$\mathrm{R}_\oplus$, one a planet of 4.6\,$\mathrm{R}_\oplus$, and three giant planets of 12--15\,$\mathrm{R}_\oplus$. Fig.~\ref{fig:inner-outer-sketch} shows the matched TESS and Gaia exoplanet candidates.

\section{Methods}\label{sec:methods}

Instead of estimating the occurrence rate $P(\mathrm{outer|inner})$ and $P(\mathrm{outer})$ separately, we study the enhancement factor $f$ \citep[e.g.,][]{zhuSuperEarthCold2018,liuTESSPlanetsKnown2026,lammersExcessGaiaGiant2026} as

\begin{equation}\label{bayes}
    f = \frac{P(\mathrm{outer|inner})}{P(\mathrm{outer})} = \frac{P(\mathrm{inner|outer})}{P(\mathrm{inner})}.
\end{equation}

The equation is derived with Bayes' theorem, relating inner and outer companions. $f=1$ means outer companions and inner planets are independent. $f<1$ means the inner and outer planets are mutually suppressed, and $f>1$ means they are mutually enhanced. Here the outer planets are giant planets detected by \textit{Gaia} DR4, so $P(\mathrm{outer})$ corresponds to the occurrence of distant or cold giants, $P(\mathrm{DG})$ or $P(\mathrm{CJ})$, in the literature \cite[e.g.,][]{zhuSuperEarthCold2018,vanzandtTESSKeckSurvey2025}. The inner planets are the \textit{TESS} candidates within a given radius bin $c$, so $P(\mathrm{inner})$ can represent, for example, the occurrence rate of SEs, sub-Neptunes (SNs) or HJs.

The usual approach measures $P(\mathrm{outer}\mid\mathrm{inner})$ and $P(\mathrm{outer})$ separately. With \textit{Gaia}, this would require \textit{Gaia}'s completeness for every star, which would lead to our own search for astrometric companions with injection--recovery tests. Instead, we measure $f$ from the \textit{Gaia} side. Among the stars with a \textit{Gaia} giant planet, we count how often \textit{TESS} find an inner planet, $P(\mathrm{inner}\mid\mathrm{outer})$, and compare it with how often \textit{TESS} would have found one if the two were unrelated, $P(\mathrm{inner})$. Because we condition on what \textit{Gaia} detected, its completeness drops out. As we also have a uniformly detected \textit{TESS} candidates sample \citep{lafargaAutomaticSearchTransiting2026}, the detection of \textit{TESS} candidates becomes simple table cross-matching. For this method, we must assume that \textit{Gaia} and \textit{TESS} detections do not influence each other, that is, the astrometric signal of an inner planet is negligible, and we only select the \textit{Gaia} planets based on \textit{Gaia} data alone.

$P(\mathrm{inner})$ must refer to stars that \textit{TESS} observed in the same way as the \textit{Gaia} hosts. In principle, it follows from the occurrence rates of Papers~I and II multiplied by the completeness of our pipeline around each host.
But if we only care about the enhancement factor, which is a ratio, the completeness cancels out. For each host, we find control stars with very similar properties and count their \textit{TESS} candidates. Their detection rate is the rate expected around the host if $f = 1$. The controls are ordinary field stars, some of which host undetected giant planets, so they measure $P(\mathrm{inner})$ itself, and the numerator and denominator of $f$ come from the same stars, searched by the same pipeline. The remaining subsections formalise this, accounting for the reliabilities of both kinds of planet and for the uncertainties of their radii and masses.

\subsection{Control samples}\label{sec:controls}
The control samples should match the \textit{Gaia} hosts in terms of their detection sensitivity.
For each Gaia exoplanet host, we draw 50 controls from $S$ (excluding $H$) that are nearest to the host in six parameters: \textit{TESS} magnitude, effective temperature and stellar radius $R_\star$, which set the transit depth and the photometric precision; distance and absolute ecliptic latitude $|\beta|$, which also follow how \textit{Gaia} and \textit{TESS} observed the star ($|\beta|$ roughly sets the number of \textit{TESS} sectors); and the contamination ratio, the dilution by nearby stars, where the TIC stores it. Hosts without a contamination ratio are matched to stars without one. We use the logarithms of $R_\star$, distance and contamination ratio, whose distributions are skewed. We do not match in metallicity, which the TIC gives for only a quarter of the stars. But we do find the median metallicity of our hosts is about 0.09 dex higher than that of the weighted control sample for those metallicities which are available.

We also match RUWE. \texttt{RAVEN}'s priors for the scenarios with a bound stellar companion depend on the \textit{Gaia} DR3 RUWE of the star, and an orbiting giant planet may raise its host's RUWE, so \textit{Gaia} hosts can be vetted differently from typical stars. As the priors change discreetly and only at RUWE of 1.05 and 1.4, we draw each host's controls for three RUWE bands: RUWE $< 1.05$, $1.05 \le$ RUWE $< 1.4$ or RUWE $\ge 1.4$.

Matching is greedy and without replacement, taking the hosts in random order. For the 3198 hosts with a TIC radius, distance and RUWE, this gives 159\,900 controls. For every matched variable, the two-sample Kolmogorov--Smirnov test between hosts and controls gives $p > 0.1$. As a sanity check, we create a control sample in which the Gaia hosts are replaced by 3,198 stars drawn at random from S (excluding H) and weighted equally. The controls predict the mean detection rate for these random stars to within 2 percent.

\subsection{Observed and expected detections}
For each star $h$, host or control, the probability that at least one of its \textit{TESS} candidates is a real planet in radius bin $c$ is
\begin{equation}
n_{hc} = 1 - \prod_{k \in h} \left(1 - r_k\,P_k(c)\right),
\label{eq:nhc}
\end{equation}
where $r_k$ is the reliability of our \textit{TESS} candidate $k$ and $P_k(c)$ the probability that its radius lies in the bin, which is derived from our planet radius posterior. We count stars rather than planets, around hosts and controls' stellar systems, which avoids modelling the multiplicity of inner systems.

We estimate the expected value of $n_{hc}$ for host $h$ if $f = 1$ by the mean over its own 50 controls $K_h$,
\begin{equation}
b_{hc} = \frac{1}{50} \sum_{j \in K_h} n_{jc}.
\label{eq:bhc}
\end{equation}
With $\sim10^{-3}$ candidates per star, $b_{hc}$ is zero for most hosts, but the posterior needs only its weighted sum over the hosts, $\mu_c = \sum_h r_{G,h}\,b_{hc}$, which runs over all the controls. 

Around the \textit{Gaia} hosts we count $N_c = \sum_h r_{G,h}\,n_{hc}$ detections in bin $c$. The two sums are the weighted numbers of hosts with an inner planet detected by \textit{TESS}, observed ($N_c$) and expected ($\mu_c$). \textit{TESS}'s detection probability enters both of them, so their ratio corresponds to $P(\mathrm{inner}\mid\mathrm{outer})/P(\mathrm{inner})$ in equation~(\ref{bayes}).

We treat $N_c$ as a Poisson count with mean $f_c\,\mu_c$. With the Jeffreys prior, $\Gamma(1/2, 0)$, the conjugate posterior of $f$ is
\begin{equation}
f_c \sim \mathrm{Gamma}(N_c + \tfrac{1}{2}, \mu_c)
\end{equation}
We analyse each radius bin $c$ separately, corresponding to different inner planet types.

\section{Results}\label{sec:results}
\subsection{The enhancement factor}
\begin{figure}
    \centering
    \includegraphics[width=\linewidth]{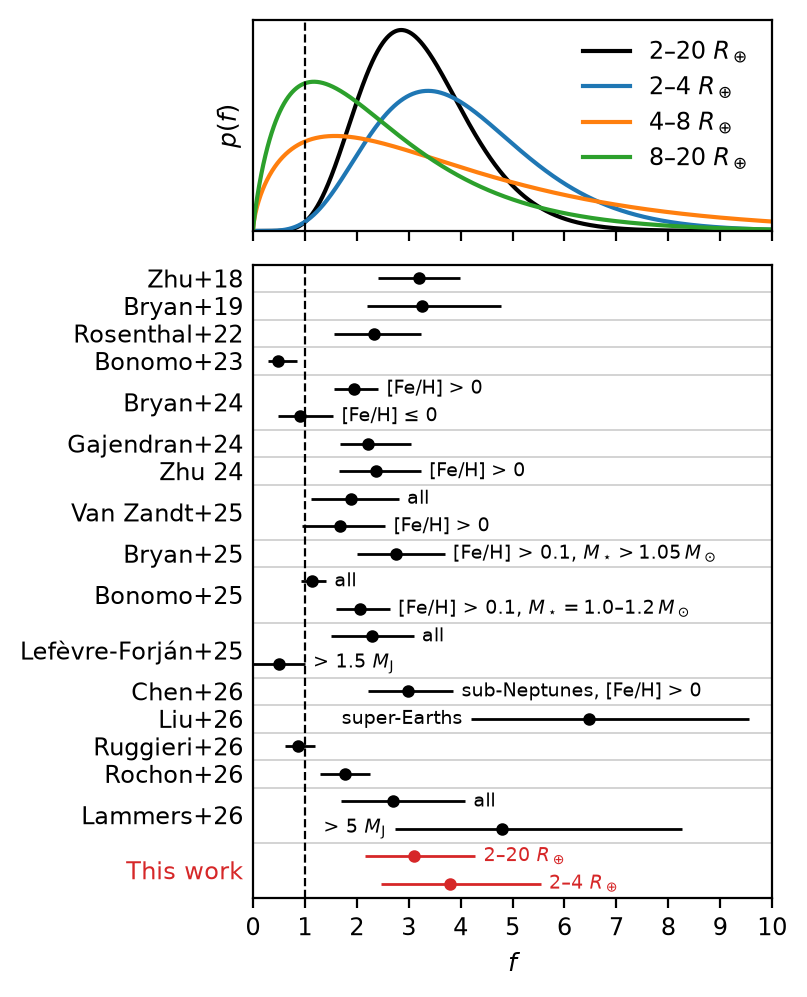}
    \caption{Upper panel: posterior of $f$ for each radius bin. Lower panel: our $f$ for 2--20 and 2--4\,$\mathrm{R}_\oplus$ (red), compared with published values \citep[from top to bottom:][]{zhuSuperEarthCold2018,bryanExcessJupiterAnalogs2019,rosenthalCaliforniaLegacySurvey2022,bonomoColdJupitersImproved2023,bryanFriendsNotFoes2024,gajendranConstrainingPlanetaryFormation2024,zhuMetallicityDimensionSuper2024,vanzandtTESSKeckSurvey2025,bryanResolvingSuperEarthGas2025,bonomoColdJupitersSmall2025,lefevre-forjanSaturnsNotSuperJupiters2025,chenSubNeptunesShowStronger2026a,liuTESSPlanetsKnown2026,ruggieriGAPSProgrammeHARPSN2026,rochonFirstLookAstrometric2026,lammersExcessGaiaGiant2026}; labels mark subsamples. Points show medians and bars 68 per cent intervals. Where a study gives the conditional and field rates separately, we draw each from a split normal distribution with its quoted uncertainties and take the percentiles of their ratio. Dashed lines mark $f = 1$.}
    \label{fig:f}
\end{figure}

Table~\ref{tab:results} and the upper panel of Fig.~\ref{fig:f} show the posterior of $f$ for each radius bin. For all inner planets (2--20\,$\mathrm{R}_\oplus$), the 11 hosts with a candidate give $N_c = 8.30$ against $\mu_c = 2.73$, so $f = 3.10^{+1.18}_{-0.94}$, with a 99.7 per cent probability that $f > 1$. Therefore, close-in planets are about three times as common around stars that host a \textit{Gaia} giant planet as around similar field stars.

For SNs (2--4\,$\mathrm{R}_\oplus$), $f = 3.79^{+1.75}_{-1.33}$, also with a probability above 99 per cent that $f > 1$, similar to the value for all inner planets, which SNs dominate. Neptune-sized planets (4--8\,$\mathrm{R}_\oplus$) give $f = 3.20^{+3.51}_{-1.99}$, and HJs (8--20\,$\mathrm{R}_\oplus$) $f = 2.10^{+2.13}_{-1.25}$. With only one and three hosts, these bins cannot significantly determine whether there is an excess.

\begin{table}
\centering
\caption{Posterior of the enhancement factor $f$ for each radius bin. Hosts: number of host systems. $N_c$ and $\mu_c$ are the weighted numbers of hosts with an inner planet, observed and expected if $f = 1$. $f$ is estimated enhancement factor with the median and 68 per cent interval.}
\label{tab:results}
\setlength{\tabcolsep}{4pt}
\renewcommand{\arraystretch}{1.2}
\begin{tabular}{lcccc}
\hline
Bin $c$ ($\mathrm{R}_\oplus$) & Hosts & $N_c$ & $\mu_c$ & $f$ \\
\hline
2--4 & 7 & 5.84 & $1.58 \pm 0.17$ & $3.79^{+1.75}_{-1.33}$ \\
4--8 & 1 & 1.16 & $0.42 \pm 0.08$ & $3.20^{+3.51}_{-1.99}$ \\
8--20 & 3 & 1.36 & $0.73 \pm 0.11$ & $2.10^{+2.13}_{-1.25}$ \\
2--20 & 11 & 8.30 & $2.73 \pm 0.22$ & $3.10^{+1.18}_{-0.94}$ \\
 \hline
\end{tabular}
\end{table}

\subsection{Inner planet occurrence rate given outer companion}
Given $f$ and $P(\mathrm{inner})$ from our \textit{TESS} occurrence rates, equation~(\ref{bayes}) gives $P(\mathrm{inner}\mid\mathrm{outer}) = f\,P(\mathrm{inner})$. Paper~I found $P(\mathrm{inner}) = 9.4^{+0.7}_{-0.6}$ per cent for $0.5 < P_\mathrm{orb} < 16$\,d and 2--20\,$\mathrm{R}_\oplus$, and its occurrence map gives $8.2^{+0.7}_{-0.6}$, $0.48^{+0.05}_{-0.04}$ and $0.65^{+0.09}_{-0.06}$ per cent for 2--4, 4--8 and 8--20\,$\mathrm{R}_\oplus$. Hence $P(\mathrm{inner}\mid\mathrm{outer}) = 29^{+11}_{-9}$ per cent for 2--20\,$\mathrm{R}_\oplus$, and $31^{+15}_{-11}$, $1.5^{+1.7}_{-1.0}$ and $1.4^{+1.4}_{-0.8}$ per cent for the three bins. So approximately a third of the stars with a \textit{Gaia} giant planet host a close-in planet larger than $2\,\mathrm{R}_\oplus$. Strictly, $f$ compares fractions of stars with at least one inner planet, whereas our Paper~I counts planets per star. We neglect the difference at this uncertainty level, because most of our host stars have only one candidate.

\section{Discussion}
\subsection{Robustness test}\label{sec:robust}
To test the robustness of our results, we repeat the measurement with the following variants: (1) $m_\mathrm{max} = 13\,\mathrm{M_J}$; (2) only hosts with $r_G > 0.9$ (1061 hosts), whose companions are almost certainly planets; (3) only orbits with significance above 10 (704 hosts); (4) only the 385 \textit{TESS} candidates with $r_k > 0.99$, around hosts and controls; (5) no exoplanet-pipeline orbits (2869 hosts); and (6) no \texttt{OrbitalPoorlyConstrained} orbits (2767 hosts). Because each host's expected count comes from its own controls, a subset of hosts can only reduce $N_c$ and $\mu_c$.

\begin{figure}
    \centering
    \includegraphics[width=\linewidth]{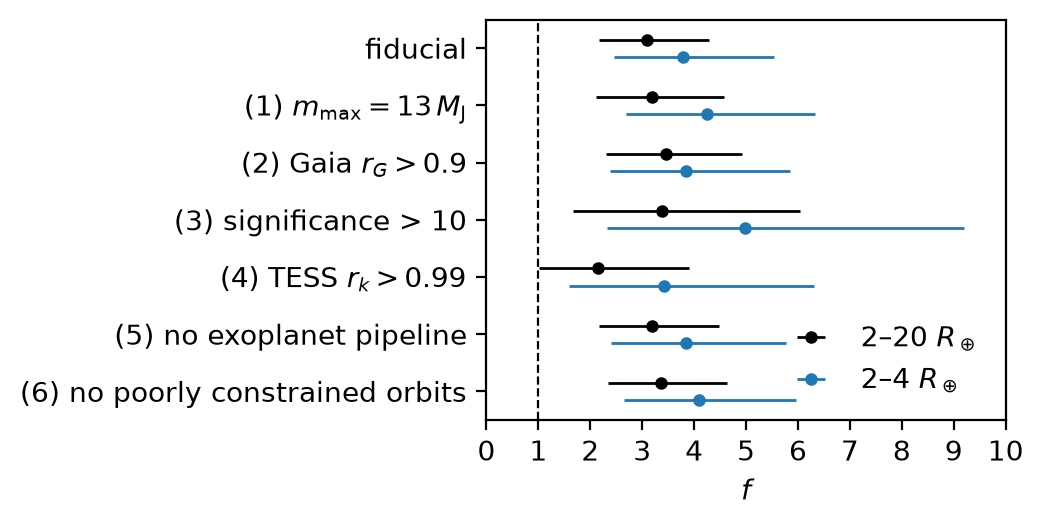}
    \caption{Posterior results of our robustness tests of $f$. The median and 68 per cent interval are shown for 2--20\,$\mathrm{R}_\oplus$ (black) and 2--4\,$\mathrm{R}_\oplus$ (blue), for the fiducial analysis and each variant described in Section~\ref{sec:robust}.}
    \label{fig:robust}
\end{figure}

Fig.\ref{fig:robust} shows the posteriors of $f$ in every variant. The 68 per cent interval of $f$ always lies above 1 for both 2--20 and 2--4\,$\mathrm{R}_\oplus$. With $m_\mathrm{max} = 13\,\mathrm{M_J}$, $f = 3.18^{+1.38}_{-1.07}$ for all inner planets and $4.25^{+2.08}_{-1.56}$ for SNs, so the excess does not come from companions above the deuterium-burning limit. The cleaner \textit{Gaia} samples, (2) and (3), give slightly higher $f$, 3.4--3.6 for 2--20\,$\mathrm{R}_\oplus$, as expected if spurious orbits dilute the signal, although the differences are well within the uncertainties. The strictest \textit{TESS} cut $r_k > 0.99$, keeps two of the 11 joint systems and gives $f = 2.14^{+1.77}_{-1.13}$, lower but consistent with the fiducial value. Neither the exoplanet pipeline nor the poorly constrained orbits affect the result.

The transit probabilities for Gaia hosts and our control sample may differ if Gaia’s sensitivity to inclination angle varies for outer giants. We anticipate that Gaia may have a slight preference for face-on orbits. If inner planets and outer giants are mutually aligned, our control sample could miss some transiting planets, causing $f$ to be underestimated. Quantifying this effect would require a thorough study to estimate the inclination angle detection bias in Gaia astrometry. We leave this to future work.

\subsection{Comparison with previous results}\label{sec:comp}
The lower panel of Fig.~\ref{fig:f} compares our $f$ with published values. Most come from RV surveys and condition on the inner planet; \citet{liuTESSPlanetsKnown2026} and \citet{ruggieriGAPSProgrammeHARPSN2026} condition on the outer planet, as we do, and \citet{rochonFirstLookAstrometric2026} and \citet{lammersExcessGaiaGiant2026} use \textit{Gaia} astrometry. No study has uniform detection for both inner and outer planets as we do here, showing the least selection bias.

Although each work's definition of close-in and outer planets are different, our $f$ agrees with the 2--3-fold excess of most earlier studies \citep{zhuSuperEarthCold2018,bryanExcessJupiterAnalogs2019,rosenthalCaliforniaLegacySurvey2022,gajendranConstrainingPlanetaryFormation2024,vanzandtTESSKeckSurvey2025}, but not with the absence of an excess in \citet{bonomoColdJupitersImproved2023,bonomoColdJupitersSmall2025} and \citet{ruggieriGAPSProgrammeHARPSN2026}. Several studies find the excess mainly around metal-rich stars \citep{bryanFriendsNotFoes2024,zhuMetallicityDimensionSuper2024,bryanResolvingSuperEarthGas2025,bonomoColdJupitersSmall2025,chenSubNeptunesShowStronger2026a}. Our hosts are more metal-rich than their controls (Section~\ref{sec:controls}), as expected for giant planet hosts, and our $f$ for SNs agrees with that of \citet{chenSubNeptunesShowStronger2026a} for sub-Neptunes around stars with [Fe/H] > 0, $2.98^{+0.88}_{-0.76}$. \citet{liuTESSPlanetsKnown2026} found a larger $f$ for hot super-Earths, $6.5^{+3.1}_{-2.3}$, still consistent with ours for SNs (0.9 $\sigma$).

The outer-planet mass is another factor. \citet{lefevre-forjanSaturnsNotSuperJupiters2025} found that super-Jupiters above $1.5\,\mathrm{M_J}$ are not more common in systems with inner SEs ($f = 0.5 \pm 0.5$). In contrast, our outer planets are mostly super-Jupiters and show a clear excess. \citet{lammersExcessGaiaGiant2026} also report $f = 4.8^{+3.5}_{-2.1}$ for \textit{Gaia} giants above $5\,\mathrm{M_J}$. With \textit{Gaia} DR2 and DR3, \citet{rochonFirstLookAstrometric2026} found a smaller excess, $1.77 \pm 0.49$, for companions of 1--80\,$\mathrm{M_J}$.

Taken together, the high metallicity and the consistent significant correlation with giant-planet mass lead us to favour the theory that outer giants and inner planets form in a solid-rich disk, rather than that outer giants suppress or block the formation of inner planets.

\section{Conclusions}\label{sec:conclusion}
We measured how often close-in \textit{TESS} planet candidates occur around stars with \textit{Gaia} DR4 giant planets, relative to control stars matched to each host, among the same 2.1 million FGK main-sequence stars. Our main findings are as follows: 
\begin{itemize}
\item Close-in planets of 2--20\,$\mathrm{R}_\oplus$ within 16\,d are $f = 3.10^{+1.18}_{-0.94}$ times as common around stars with a \textit{Gaia} giant planet, with $f > 1$ at 99.7 per cent probability. For SNs, $f = 3.79^{+1.75}_{-1.33}$.
\item With the occurrence rates of Paper~I, $29^{+11}_{-9}$ per cent of stars with a \textit{Gaia} giant planet host such a close-in planet.
\item The excess persists for a $13\,\mathrm{M_J}$ planet boundary, for cleaner \textit{Gaia} samples, without the exoplanet-pipeline orbits and, with a larger uncertainty, for the most reliable \textit{TESS} candidates.
\item It agrees with most RV studies and with recent Gaia result \citep{lammersExcessGaiaGiant2026}, and shows that the excess holds for outer super-Jupiters.
\end{itemize}
Our hosts show slightly metal-richer than their controls, so part of the enhancement may be caused by metallicity. In the future, we will measure metallicities uniformly for our \textit{TESS} stellar sample, which will provide an independent check to quantify the effect of metallicity. \textit{Gaia} DR5, with twice the time baseline, will extend the outer planets to longer periods and lower masses, allowing a clearer view of the broader picture.

\section*{Acknowledgements}
This paper includes data collected by the \textit{TESS} mission. Funding for the \textit{TESS} mission is provided by the NASA Explorer Program. Resources supporting this work were provided by the NASA High-End Computing (HEC) Program through the NASA Advanced Supercomputing (NAS) Division at Ames Research Center for the production of the SPOC data products. This work has made use of data from the European Space Agency (ESA) mission Gaia (https://www. cosmos.esa.int/gaia), processed by the Gaia Data Processing and Analysis Consortium (DPAC, https://www.cosmos.esa.int/web/gaia/dpac/consortium). Funding for the DPAC has been provided by national institutions, in particular the institutions participating in the Gaia Multilateral Agreement. This research was funded by the UKRI (Grants ST/X001121/1, EP/X027562/1).
AI tools provided helpful suggestions for constructing the control sample and added missing references, as well as assisted with plotting and language polishing.

\section*{Data Availability}

The inclusion of a Data Availability Statement is a requirement for articles published in MNRAS. Data Availability Statements provide a standardised format for readers to understand the availability of data underlying the research results described in the article. The statement may refer to original data generated in the course of the study or to third-party data analysed in the article. The statement should describe and provide means of access, where possible, by linking to the data or providing the required accession numbers for the relevant databases or DOIs.



\bibliographystyle{mnras}
\bibliography{OuterComp} 




\appendix






\bsp	
\label{lastpage}
\end{document}